\documentclass[twocolumn,10pt]{article}
\usepackage[margin=2cm]{geometry}

\usepackage{amsmath,amssymb,amsfonts}
\usepackage{graphicx}
\usepackage{natbib}
\usepackage{hyperref}
\usepackage{booktabs}
\usepackage{multirow}
\usepackage{authblk} 
\setcitestyle{authoryear,open={(},close={)}}
\usepackage{tabularx}

\providecommand{\keywords}[1]{\textbf{\textit{Keywords:}} #1}

\title{\textbf{Homogeneous Analysis of the Most Distant Old Open Cluster Berkeley 29}\\[0.4em]
\normalsize\textit{Accepted for publication in Astronomische Nachrichten} (DOI: \href{https://doi.org/10.1002/asna.70183}{10.1002/asna.70183})}

\author[1]{S. Ko\c{c}\thanks{E-mail: seliz.koc@galata.edu.tr}}

\affil[1]{\small Istanbul Galata University, Faculty of Engineering and Natural Sciences, Department of Data Science and Analytics, 34440 Beyo\u{g}lu, Istanbul, T\"{u}rkiye}

\date{\small\today}

\begin{document}

\maketitle

\begin{abstract}
In this study, we investigate the remarkably distant open cluster Berkeley 29 and present a comprehensive astrophysical and kinematic analysis utilizing the high-precision \textit{Gaia} DR3 database.
By applying the five-dimensional \textsc{UPMASK} clustering algorithm to the astrometric subspace, we isolate a high-purity sample of 135 stellar members ($P \ge 0.75$) within a structural limiting radius of $r_{\rm lim} = 8.25 \pm 0.43\,\text{arcmin}$. The systemic proper motion of the cluster is tightly constrained to $(\mu_{\alpha}\cos\delta, \mu_{\delta}) = (0.166 \pm 0.030, -1.050 \pm 0.027)\,\text{mas\,yr}^{-1}$. Through rigorous \textsc{PARSEC} isochrone fits to the observed \textit{Gaia} colour--magnitude diagram, the fundamental parameters of the system are determined, yielding a colour excess of $E(G_{\rm BP}-G_{\rm RP}) = 0.153 \pm 0.046\,\text{mag}$, a sub-solar metallicity-aligned age of $t = 3300 \pm 200\,\text{Myr}$, and an extreme heliocentric distance of $d = 14086 \pm 588\,\text{pc}$. Three-dimensional backward orbital integration within the \texttt{MWPotential2014} framework---anchored by a weighted mean heliocentric radial velocity of $\langle V_r \rangle = 25.49 \pm 0.24\,\text{km\,s}^{-1}$---reveals that Berkeley 29 traces a highly eccentric ($e = 0.247$) cross-boundary boxy orbit, achieving a remarkable maximum vertical extension of $Z_{\rm max} = 2.22\,\text{kpc}$. Residing at an unprecedented present-day Galactocentric radius of $R_{\rm gc} = 21.70\,\text{kpc}$, our findings confirm that Berkeley 29 exhibits prominent thick disc-like orbital dynamics, solidifying its status as one of the most remote surviving stellar aggregates at the absolute periphery of the Milky Way.
\end{abstract}


\section{Introduction} \label{sec:intro}

Open clusters (OCs) are fundamental building blocks for reconstructing the chemical and dynamical history of the Milky Way. As groups of stars born from the same molecular cloud, OCs share a common age, distance, and initial chemical composition. Therefore, they serve as ideal ``standard candles'' and laboratories for studying stellar properties and Galactic disc kinematics \citep{Lada_2003, Kim_2017}. While thousands of OCs have been identified within the solar neighborhood, those located in the extreme outer Galactic disc are particularly valuable. These distant systems act as critical probes for the properties of the disc's edge, the slope of the radial metallicity gradient, and the transition between the disc and the Galactic halo \citep{Friel1995}.

Berkeley 29 occupies a unique position in this context. Situated in the third Galactic quadrant toward the anti-center direction ($l \approx 197^{\circ}.95, b \approx +7^{\circ}.98$), it is recognized as one of the most distant open clusters currently known in our Galaxy. Its location at the extreme periphery of the disc makes it an ideal laboratory for investigating the efficiency of radial migration and the survival of stellar systems in low-density environments. 

The cluster was first studied in detail by \citet{Kaluzny_94}, whose $VI$ photometry suggested an extreme heliocentric distance exceeding 10 kpc. Subsequent investigations further emphasized its outlier status. \citet{Tosi_04} utilized deep $BVI$ photometry to estimate an age of approximately 3.4--3.7 Gyr and a distance of $\sim$14.8 kpc. Concurrently, \citet{Carraro2004} derived a distance of 13.2 kpc and a slightly older age of 4.3 Gyr, highlighting the sensitivity of these parameters to the adopted metallicity and extinction laws. Spectroscopic studies, such as those from the Gaia-ESO survey, have indicated a sub-solar metallicity of $[{\rm Fe/H}] = -0.36 \pm 0.07$ dex \citep{Randich_2022}, consistent with its distant outer-disc origin.

\begin{table*}[ht!]
\centering
\caption{Comprehensive integrated compendium of structural, kinematic, and chemical parameters for the old open cluster Berkeley 29 compiled from historical literature and recent space missions.}
\label{tab:master_literature_b29}
\resizebox{\textwidth}{!}{%
\begin{tabular}{lcccccccc}
\toprule
Reference & Age (Gyr) & $E(B-V)$ (mag) & $d_{\odot}$ (kpc) & $V_r$ (\text{km\,s}$^{-1}$) & $\varpi$ (mas) & $\mu_{\alpha}\cos\delta$ (\text{mas\,yr}$^{-1}$) & $\mu_{\delta}$ (\text{mas\,yr}$^{-1}$) & [Fe/H] (dex) \\
\midrule
\citet{Kaluzny_94} & $\approx 4.0$ & 0.21 & 10.5 & --- & --- & --- & --- & $\lesssim -1.00$ \\
\citet{Tosi_04} & 3.4 -- 3.7 & 0.10 -- 0.13 & 13.2 -- 14.5 & --- & --- & --- & --- & $\approx -0.70$ \\
\citet{Carraro2004} & 2.1 & 0.01 & $\approx 15.0$ & --- & --- & --- & --- & $-0.30$ \\
\citet{Yong_05} & --- & --- & --- & $24.7 \pm 0.2$ & --- & --- & --- & --- \\
\citet{Sestito_08} & --- & --- & --- & --- & --- & --- & --- & $-0.31 \pm 0.03$ \\
\citet{Frinchaboy_08} & $3.8 \pm 0.2$ & 0.13 & $13.15 \pm 0.1$ & --- & --- & --- & --- & $-0.57 \pm 0.03$ \\
\citet{Krone-Martins_2010} & --- & --- & --- & --- & --- & $+0.56 \pm 0.45$ & $-4.29 \pm 0.32$ & --- \\
\citet{Heiter_2014} & --- & --- & --- & --- & --- & --- & --- & $-0.36$ \\
\citet{Dias_2014} & --- & --- & --- & --- & --- & $-2.26 \pm 3.99$ & $-5.99 \pm 4.75$ & --- \\
\citet{Netopil_2016} & --- & --- & --- & --- & --- & --- & --- & $-0.47$ \\
\citet{Loktin_2017} & --- & --- & 14.87 & $28.40 \pm 1.13$ & --- & $-2.260 \pm 0.460$ & $-5.990 \pm 0.550$ & --- \\
\citet{Cantat-Gaudin_2018} & --- & --- & --- & --- & $0.023 \pm 0.053$ & $+0.151 \pm 0.067$ & $-1.010 \pm 0.104$ & --- \\
\citet{Soubiran_2018} & --- & --- & --- & $50.58 \pm 0.94$ & --- & --- & --- & --- \\
\citet{Carrera_2019} & --- & --- & --- & $25.27 \pm 0.31$ & --- & --- & --- & --- \\
\citet{Cantat-Gaudin_2020} & --- & --- & --- & --- & $0.023 \pm 0.012$ & $+0.151 \pm 0.021$ & $-1.010 \pm 0.025$ & --- \\
\citet{Cantat-Gaudin-Anders_2020} & 3.3 -- 3.5 & 0.12 & 13.0 -- 13.5 & --- & $0.023 \pm 0.053$ & $+0.151 \pm 0.067$ & $-1.010 \pm 0.104$ & $-0.35$ \\
\citet{Zhong_2020} & --- & --- & --- & --- & --- & --- & --- & $-0.366$ \\
\citet{Donor_2020} & --- & --- & --- & $25.9 \pm 0.7$ & --- & --- & --- & $-0.49$ \\
\citet{Spina_2021} & --- & --- & 8.17 & --- & $0.008 \pm 0.042$ & $+0.146 \pm 0.051$ & $-0.988 \pm 0.083$ & $-0.480$ \\
\citet{Poggio_2021} & --- & --- & 12.60 & --- & $0.036 \pm 0.074$ & $+0.106 \pm 0.060$ & $-1.039 \pm 0.043$ & --- \\
\citet{Tarricq_2021} & --- & --- & --- & $25.72 \pm 1.99$ & --- & --- & --- & --- \\
\citet{Magrini_2021} & --- & --- & 12.60 & $25.8 \pm 0.3$ & --- & --- & --- & $-0.39$ \\
\citet{Netopil_2022} & --- & --- & 13.18 & --- & --- & --- & --- & $-0.49$ \\
\citet{Perren_2022} & --- & --- & 14.41 & --- & --- & --- & --- & $-0.21$ \\
\citet{Randich_2022} & 3.09 & 0.12 & $\approx 13.5$ & --- & --- & --- & --- & $-0.36$ \\
\citet{Fu_2022} & --- & --- & --- & $20.11 \pm 2.39$ & --- & --- & --- & $-0.404$ \\
\citet{Gaia_DR3} & --- & --- & --- & $25.38 \pm 1.54$ & $0.073 \pm 0.076$ & $+0.106 \pm 0.060$ & $-1.039 \pm 0.043$ & --- \\
\citet{Magrini_2023} & --- & --- & --- & --- & --- & --- & --- & $-0.36$ \\
\citet{Hunt_2023}, \citet{Hunt_2024} & $\approx 2.51$ & 0.12 -- 0.20 & 13.5 -- 14.1 & --- & --- & --- & --- & 0.00 \\
\bottomrule
\end{tabular}%
}
\end{table*}

In this study, we leverage the high-precision astrometry, photometry, and radial velocities from the \textit{Gaia} Data Release 3 \citep[\textit{Gaia} DR3,][]{Gaia_DR3} to perform a definitive analysis of Berkeley 29. By utilizing a robust membership algorithm, we aim to extract a high-purity sample of cluster members to refine the cluster's spatial structure, age, distance, and orbital kinematics.

\section{Data Description and Target Selection} \label{sec:data}

\begin{figure}[ht!]
\centering
\includegraphics[width=0.48\textwidth]{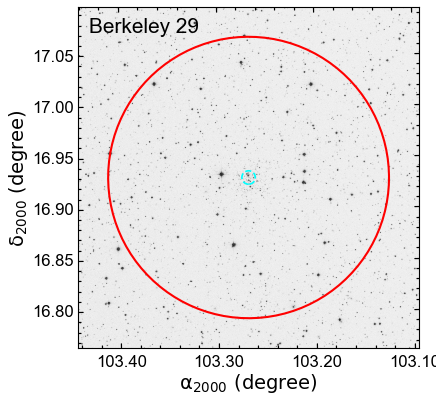}
\caption{Optical finding chart ($20^{\prime} \times 20^{\prime}$) of the remarkably distant open cluster Berkeley 29, retrieved from the STScI Digital Sky Survey (DSS-II, Red band). The axes are mapped in equatorial coordinates ($\alpha_{2000}$, $\delta_{2000}$) using the \textsc{Astropy} WCS projection framework. The central stellar concentration confirms a bound system well-isolated from the dense Galactic background field. The green dashed circle indicates the core radius ($r_{\rm c} = 0.393$ arcmin), and the red solid circle represents the limiting radius ($r_{\rm lim} = 8.249$ arcmin) derived from the radial density profile analysis.}
\label{fig:finding_chart_b29}
\end{figure}

To establish a robust spatial and kinematic framework for the extreme outer disc open cluster Berkeley 29, we utilized a combination of deep optical imaging and high-precision space astrometry. As an initial visual anchor to verify the stellar concentration and confirm the nominal cluster center, a $20^{\prime} \times 20^{\prime}$ optical finding chart was extracted from the Space Telescope Science Institute (STScI) Digital Sky Survey (DSS-II, Red band). As illustrated in Fig.~\ref{fig:finding_chart_b29}, a well-defined, compact overdensity of faint stars is clearly discernible against the background field population at the central equatorial coordinates of $\alpha_{\rm J2000} = 103^{\circ}.2675$ and $\delta_{\rm J2000} = +16^{\circ}.9275$. 

Following this spatial identification, the primary astrometric, photometric, and spectroscopic parameters for the cluster field were queried from the \textit{Gaia} Data Release 3 (\textit{Gaia} DR3) database \citep{Gaia23}. Using the central coordinates as our pointing vector, we executed a wide-field cone search with an extraction radius of $40^{\prime}$. This expansive spatial radius was intentionally adopted to ensure complete coverage of the cluster's structural periphery and to guarantee a statistically rigorous background field sample for the subsequent decontamination procedures. The retrieved dataset compiled comprehensive five-parameter astrometry---consisting of celestial positions ($\alpha, \delta$), proper motions ($\mu_{\alpha}\cos\delta, \mu_{\delta}$), and trigonometric parallaxes ($\varpi$)---alongside high-precision integrated three-band photometry ($G, G_{\rm BP}, G_{\rm RP}$).

\begin{figure}[ht!]
\centering
\includegraphics[width=0.48\textwidth]{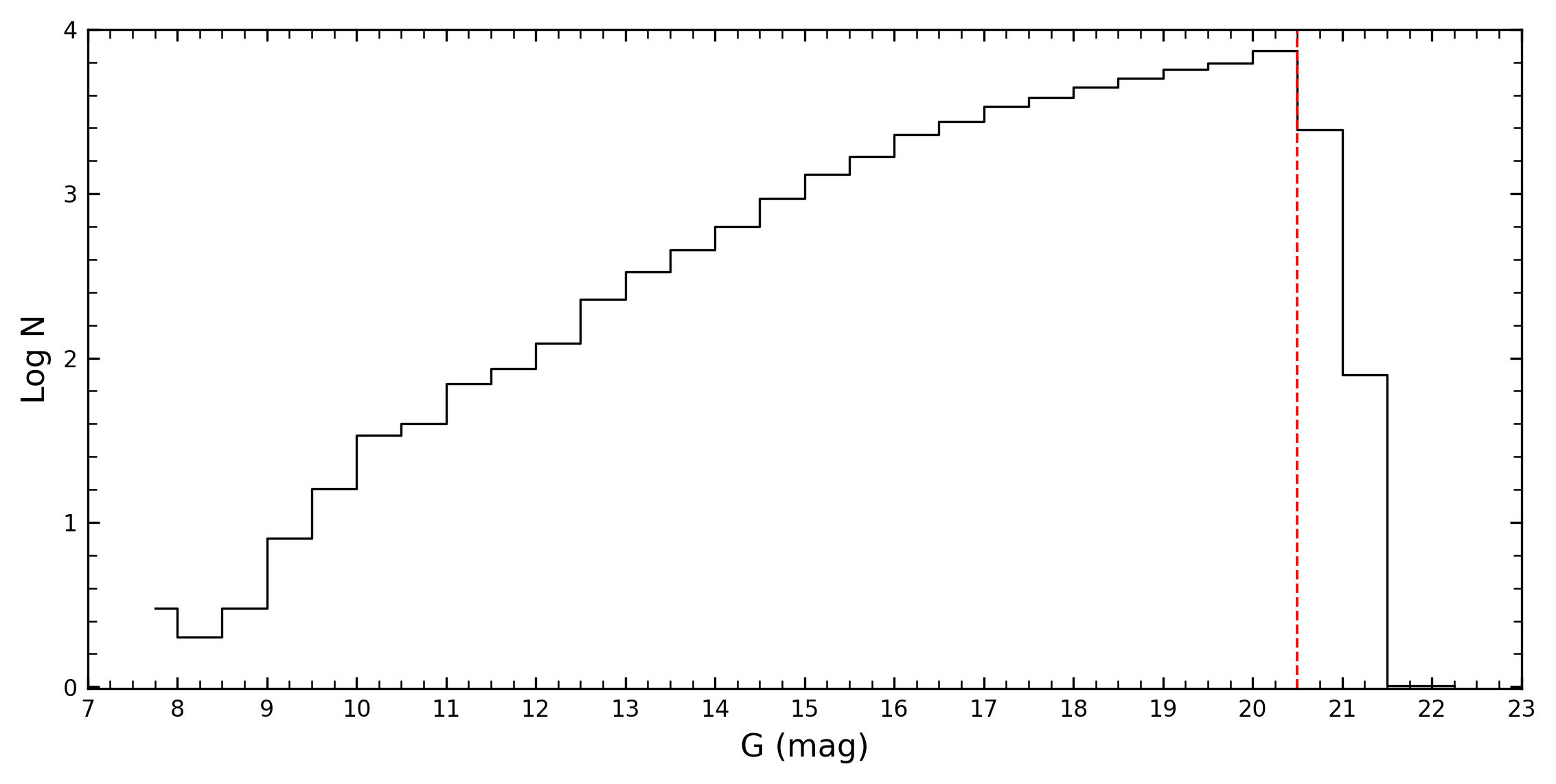}
\caption{Photometric completeness analysis for the Gaia DR3 stellar catalogue within the Berkeley 29 cluster field. The stellar count distribution is displayed as a function of the apparent $G$-band magnitude to evaluate the detection threshold. The vertical dashed line marks the adopted completeness limit of $G_{\rm lim} = 20.500$ mag, which guarantees optimal astrometric and photometric precision for the subsequent cluster membership filtering.}
\label{fig:completeness_b29}
\end{figure}

To minimize selection effects and mitigate the severe field star contamination that inherently dominates the faint end of the Galactic disc, a systematic photometric completeness analysis was performed. By evaluating the stellar frequency distribution (luminosity function) as a function of the apparent $G$-band magnitude (see Fig.~\ref{fig:completeness_b29}), the definitive completeness limit of our sample was established at $G_{\rm lim} = 20.500$ mag. At this limiting threshold, the mean photometric uncertainty in the $G$ band remains remarkably low at $\sim 0.004$ mag. To secure the highest possible astrometric precision and eliminate spurious sources with poorly constrained uncertainties from our kinematic membership algorithms, all stars fainter than $G = 20.500$ mag were conservatively pruned from the subsequent astrophysical analyses.

\section{Results} \label{sec:results}

\subsection{Spatial Structure of Berkeley 29} \label{subsec:spatial}

\begin{figure*}[ht!]
\centering
\includegraphics[width=0.60\textwidth]{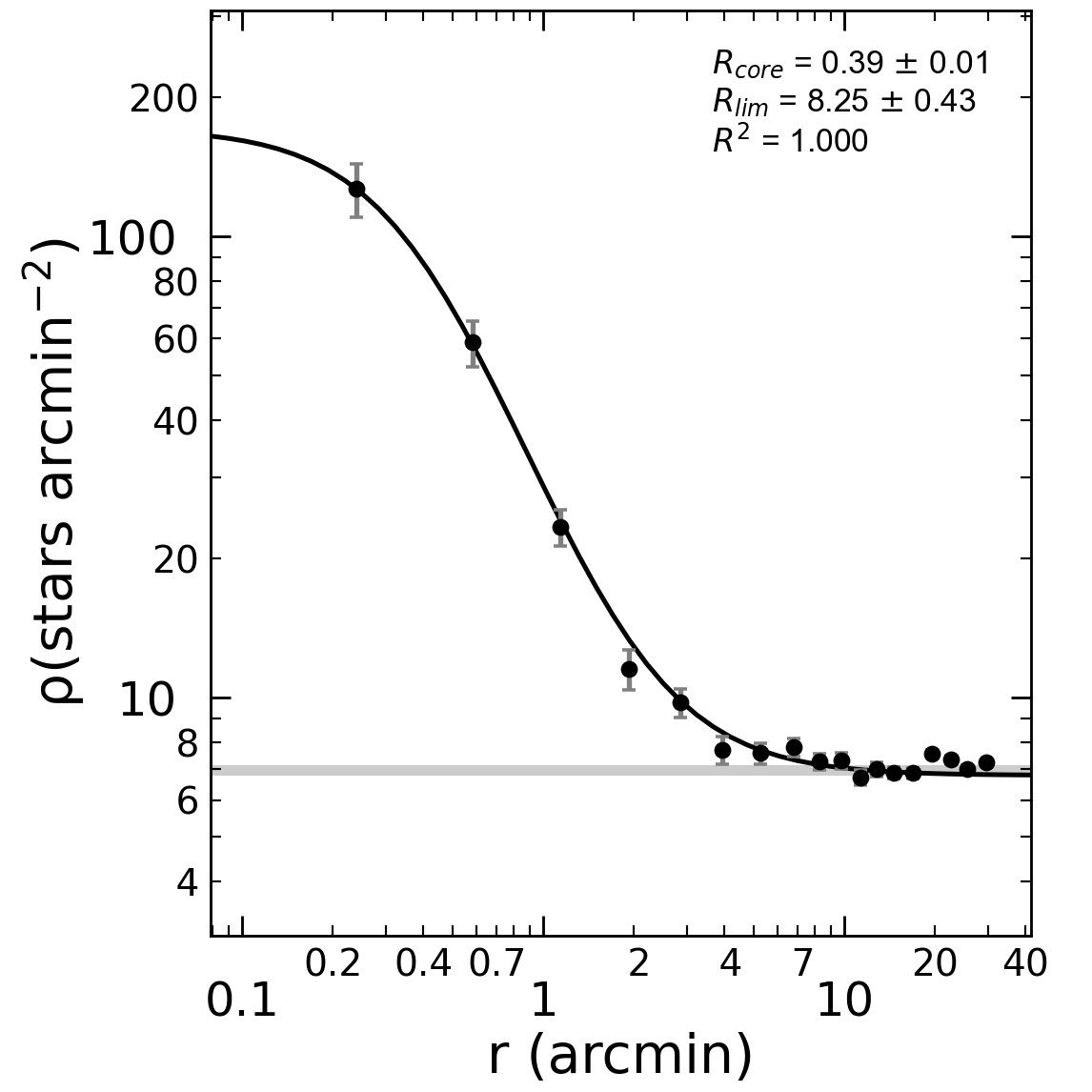}
\caption{Structural morphology and radial density profile (RDP) of Berkeley 29 derived from Gaia DR3 astrometry. Panel (a): Spatial distribution of high-purity cluster members, where the concentric circles delineate the core radius ($r_{\rm c}$) and the limiting radius ($r_{\rm lim}$), respectively. Panel (b): The empirical radial density profile (black open circles) constructed by counting stars within concentric rings. The solid curve represents the best-fitting empirical profile of \citet{King62}. The horizontal dashed line and its shaded grey envelope denote the background field star density ($f_{\rm bg}$) and its corresponding $1\sigma$ uncertainty. Panel (c): The localized 2D stellar surface density contrast map highlighting the prominent, concentrated core structure of Berkeley 29 against the background Galactic field population.}
\label{fig:Fig03}
\end{figure*}

To evaluate the spatial and structural topology of Berkeley 29, we constructed its structural Radial Density Profile (RDP) utilizing the decontaminated stellar sample. The cluster field was partitioned into a series of concentric rings centered on the nominal core, and localized stellar surface densities were systematically computed within each annular zone. As illustrated in Fig.~\ref{fig:Fig03}a, the stellar spatial distribution exhibits a distinct circular symmetry, which robustly validates our concentric ring-count analysis out to the cluster periphery. 

The resulting empirical RDP was iteratively fitted with the canonical empirical profile of \citet{King62} to constrain the characteristic structural parameters of the system, following core parameter optimization routines widely adopted for Galactic open clusters \citep[see e.g.,][]{Koc_2023, Cakmak_2024, Cinar_2024}. As shown in Fig.~\ref{fig:Fig03}b, the best-fitting King model indicates a high central stellar density of $f_{0} = 164.524 \pm 1.981\,\text{stars\,arcmin}^{-2}$ against a well-constrained background field density of $f_{\rm bg} = 6.782 \pm 0.185\,\text{stars\,arcmin}^{-2}$. From this geometric optimization, the characteristic structural scales were determined as $r_{\rm c} = 0.393 \pm 0.006\,\text{arcmin}$ for the core radius and $r_{\rm lim} = 8.249 \pm 0.429\,\text{arcmin}$ for the limiting radius (adopted hereafter as $\approx 8.25\,\text{arcmin}$).

At the adopted heliocentric distance of $d = 14086\,\text{pc}$, these angular dimensions translate to physical radii of $r_{\rm c, phys} = 1.61 \pm 0.07\,\text{pc}$ and $r_{\rm lim, phys} = 33.78 \pm 1.85\,\text{pc}$, respectively. Although a structural limiting radius of $\sim 34\,\text{pc}$ exceeds the nominal thresholds sometimes cited for dense solar-neighborhood open clusters, it remains entirely physical for an ancient ($3.3\,\text{Gyr}$) system residing in the extreme outer Galactic disc ($R_{\rm gc} \approx 21.7\,\text{kpc}$) \citep[see e.g.,][]{Kharchenko_2013, Cantat-Gaudin_2020}. In such low-density, weak Galactic tidal fields, outer-disc open clusters experience minimal external tidal truncation, allowing them to retain extended outer coronae.

As the profile extends outward, the stellar density expectedly flattens toward the periphery, smoothly merging with the ambient Galactic field population. Furthermore, the 2D surface density contrast map presented in Fig.~\ref{fig:Fig03}c visually corroborates these derived structural boundaries, confirming a highly concentrated, prominent core structurally capable of resisting external tidal disruption at the extreme edge of the Galactic disc.

\subsection{Membership Selection and Astrometric Determination} \label{subsec:membership}

Precise estimation of the fundamental astrophysical and structural parameters of an open cluster heavily relies on securing a high-purity sample of co-moving member stars. Severe field star contamination, inherently characteristic of low Galactic latitude fields and distant outer disc environments, introduces significant statistical noise that can heavily skew the derived age, distance, and chemical abundance gradients. To achieve a rigorous and unbiased kinematic decontamination for Berkeley 29, we implemented the automated Photometric Membership Assignment in Stellar Clusters \citep[UPMASK;][]{Krone-Martins_2014} methodology, utilizing the high-precision five-parameter astrometric data from the \textit{Gaia} DR3 database \citep{Gaia23}, following similar robust membership execution schemes in recent open cluster analyses \citep[see e.g.,][]{Yontan_2023}.

The UPMASK clustering algorithm was executed within a non-parametric five-dimensional astrometric subspace comprising celestial coordinates, proper motions, and trigonometric parallaxes ($\alpha, \delta, \mu_{\alpha}\cos\delta, \mu_{\delta}, \varpi$). By projecting the sample into this multivariate hyperspace, the algorithm iteratively scans for coherent groupings by employing $k$-means clustering synchronized with random forest classifiers, effectively mapping the micro-structure of the cluster against the background field distribution without relying on restrictive, pre-defined physical models \citep[see also][]{Cantat-Gaudin_2018}. Taking into account our empirically derived structural limiting radius ($r_{\rm lim} \approx 8.25\,\text{arcmin}$) and the photometric completeness threshold ($G_{\rm lim} = 20.500$ mag), UPMASK identified 164 robust, highly probable stellar members satisfying a baseline membership probability threshold of $P \geq 0.50$. Using this statistically rigorous sample, the mean systemic proper motion components of Berkeley 29 and their corresponding standard errors were tightly constrained as $(\mu_{\alpha}\cos\delta, \mu_{\delta}) = (0.151 \pm 0.027, -1.032 \pm 0.023)$~mas~yr$^{-1}$.

\begin{figure*}[ht!]
\centering
\includegraphics[width=0.75\textwidth]{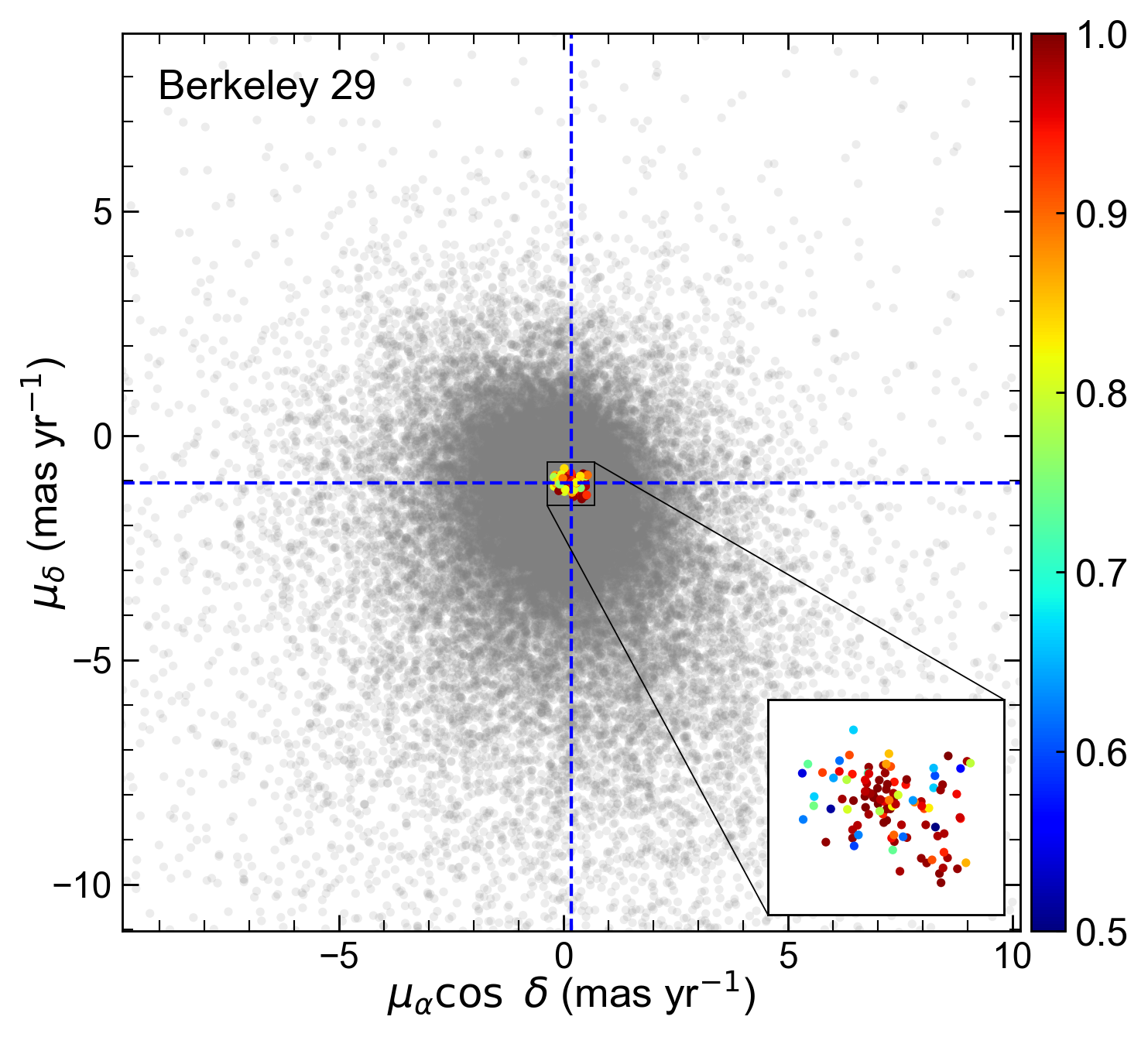}
\caption{Astrometric membership selection and proper motion distributions of Berkeley 29 derived from Gaia DR3 data. Panel (a): Vector Point Diagram (VPD) illustrating the proper motion components ($\mu_{\alpha}\cos\delta$ vs. $\mu_{\delta}$) for all extracted stars in the wide field. High-purity cluster members satisfying the selection threshold ($P \geq 0.75$) are color-coded according to their membership probabilities ($P$), whereas the decontaminated Galactic field stars are represented by background grey dots. Panels (b) and (c): Probability density histograms for $\mu_{\alpha}\cos\delta$ and $\mu_{\delta}$, respectively, where the solid black curves represent the best-fitting Gaussian profiles isolating the co-moving cluster frame.}
\label{fig:Fig04}
\end{figure*}

To demonstrate the performance of the astrometric selection, the Vector Point Diagram (VPD) of proper motions is presented in Fig.~\ref{fig:Fig04}a. Background Galactic field stars appear as scattered grey points, reflecting the kinematic dispersion of the outer disc. In contrast, applying a high-purity filter of $P \geq 0.75$ isolates the cluster members into a concentrated co-moving overdensity around the mean bulk motion. Stars with low membership probabilities ($P < 0.5$) are omitted from the zoomed-in VPD panel to maintain clarity in the high-density cluster region. This astrometric distinction is further quantified in the probability density histograms for the right ascension ($\mu_{\alpha}\cos\delta$) and declination ($\mu_{\delta}$) components (Figs.~\ref{fig:Fig04}b and \ref{fig:Fig04}c). Gaussian fits to these distributions define the kinematic parameters, showing that the UPMASK implementation effectively separates the bound cluster population from the field stars.

\subsection{Astrophysical Parameters} \label{subsec:astrophysics}

\begin{figure*}[ht!]
\centering
\includegraphics[width=0.75\textwidth]{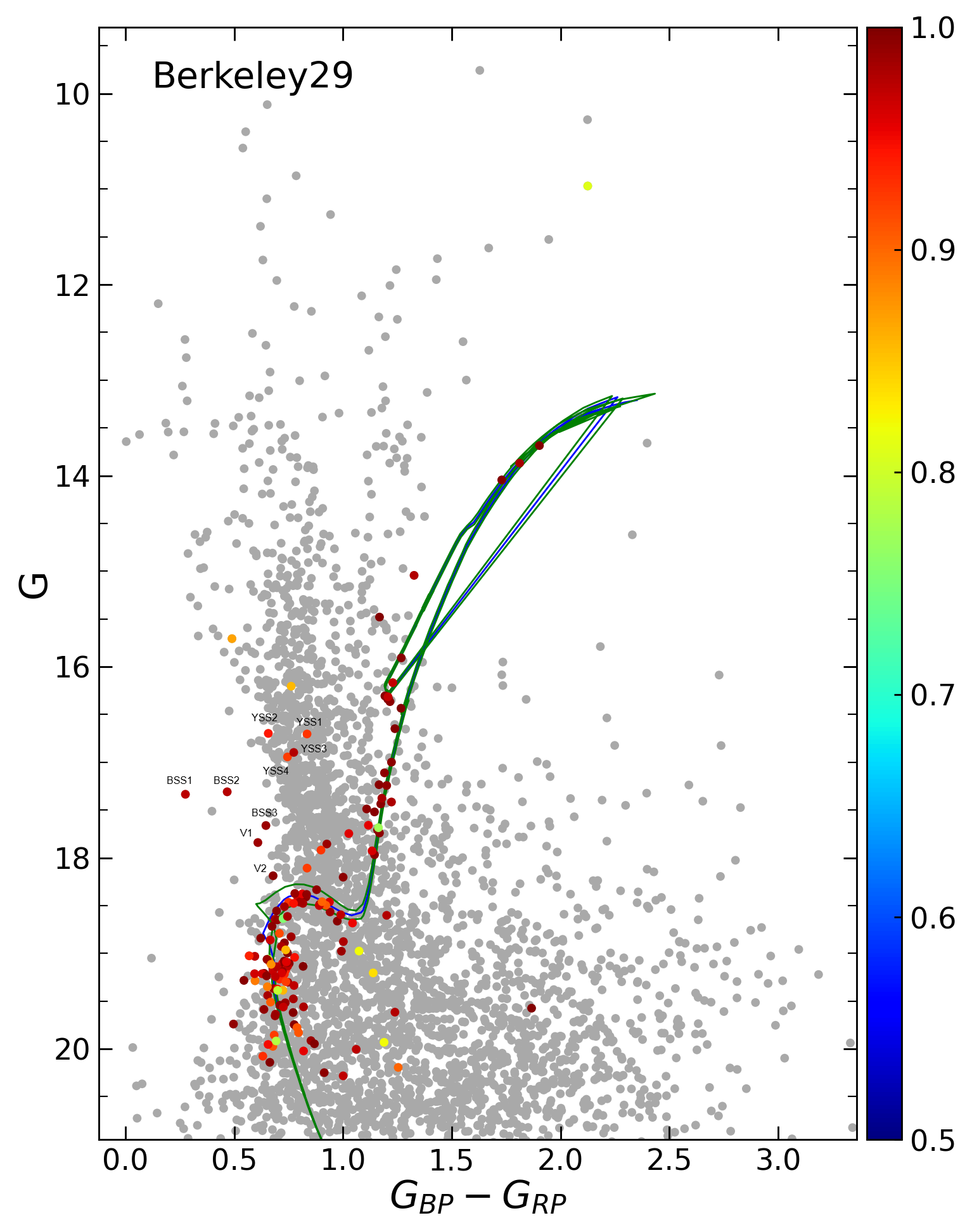}
\caption{Color-Magnitude Diagrams (CMDs) of Berkeley 29 based on Gaia DR3 photometry. Left panel: $G$ vs. $(G_{\rm BP}-G_{\rm RP})$ diagram. Right panel: $G$ vs. $(G-G_{\rm RP})$ diagram. In both panels, high-probability cluster members ($P \ge 0.50$) are color-coded according to their UPMASK membership probabilities ($P$), whereas low-probability background field stars ($P < 0.50$) are depicted as background grey points. The theoretical PARSEC isochrones, adjusted for the cluster's distance modulus, extinction, and age, are superimposed as dashed lines to delineate the main sequence, turn-off point, and giant branch evolutionary phases.}
\label{fig:Fig05}
\end{figure*}

To derive the age, distance, and colour excess of Berkeley 29, we fitted the PARSEC isochrones \citep{Bressan12} to the observed colour-magnitude diagrams (CMDs) constructed from the most likely cluster members ($P \geq 0.50$), as presented in Fig.~\ref{fig:Fig05}. We adopted a sub-solar metallicity value of $[{\rm Fe/H}] = -0.36 \pm 0.07$ dex \citep{Randich_2022} and converted it to the corresponding mass fraction $z$ for the isochrone grids.

By evaluating the morphology of the main sequence, the turn-off point, and the evolutionary phases of the giant branch simultaneously in the $G$ vs. $(G_{\rm BP}-G_{\rm RP})$ and $G$ vs. $(G-G_{\rm RP})$ planes, the best-fit isochrone effectively traces the stellar distribution, corresponding to an age of $t = 3300 \pm 200$ Myr ($3.3 \pm 0.2$ Gyr). This old-age regime classifies Berkeley 29 as a prominent old open cluster situated in the outer Galactic disc.

To account for differential reddening and interstellar extinction across the field of Berkeley 29, the extinction relations for the \textit{Gaia} DR3 passbands were adopted following the empirical formulations of \citet{Wang2019}, updated for the \textit{Gaia} DR3 photometric system using the effective wavelength definitions of \citet{Riello2021} and extinction coefficient calibrations of \citet{Sun_2021}. Specifically, the extinction ratios in the \textit{Gaia} DR3 passbands were parameterized as $A_G / E(G_{\rm BP}-G_{\rm RP}) = 1.8626$, $A_{G_{\rm BP}} / E(G_{\rm BP}-G_{\rm RP}) = 2.4101$, and $A_{G_{\rm RP}} / E(G_{\rm BP}-G_{\rm RP}) = 1.4101$, with a colour excess conversion ratio of $E(G_{\rm BP}-G_{\rm RP}) / E(B-V) = 1.410$. This formulation ensures a consistent conversion between the colour excess $E(G_{\rm BP}-G_{\rm RP})$ and individual band absorptions, fully accounting for the non-linear dependence of extinction on stellar intrinsic colour in wide photometric passbands.

The fitting procedure yielded an apparent distance modulus in the \textit{Gaia} photometric system of $\mu_{\rm G} = 16.029 \pm 0.089$ mag, which translates to an extreme heliocentric distance of $d_{\rm iso} = 14086 \pm 588$ pc. This extreme distance robustly confirms the cluster's locus at the far periphery of the Galactic anti-center direction. Furthermore, the interstellar reddening directly measured from the CMD fitting yields a colour excess of $E(G_{\rm BP}-G_{\rm RP}) = 0.153 \pm 0.046$ mag. Using the conversion factor of $1.410$, this corresponds to a classical reddening of $E(B-V) = 0.109 \pm 0.033$ mag. By adopting a selective absorption coefficient of $1.8626$, the total interstellar extinction in the $G$ band was also determined as $A_{\rm G} = 0.285 \pm 0.086$ mag.

\subsection{Search for Blue and Yellow Straggler Stars and Stellar Variability} \label{subsec:bss}

Beyond the straggler population, stellar variability was investigated within the high-purity regime using the colour--magnitude diagrams presented in Fig.~\ref{fig:Fig05}. As summarized in Table~\ref{tab:stragglers_b29}, our survey identified an RR Lyrae candidate, Gaia DR3 3110021548938222720, located near the instability strip of the horizontal branch ($G = 17.05$ mag, $P = 0.79$). Given the sub-solar metallicity ($[{\rm Fe/H}] = -0.36$ dex) and advanced age of Berkeley 29, the presence of an RR Lyrae candidate is consistent with horizontal branch evolution in old outer-disc environments.

The co-existence of blue stragglers, yellow stragglers, and variable sources at an outer Galactocentric distance ($R_{\rm gc} = 21.70$ kpc) provides context for binary fraction and evolutionary pathways. Two of the identified YSS members, YSS1 and YSS2, display elevated Renormalised Unit Weight Error (RUWE) values of 1.85 and 2.14, respectively. This astrometric excess indicates unresolved companions, linking these targets to mass-transfer binary mechanisms or merger histories. Following structural descriptions by \citet{Ferraro_2012}, the presence of YSS candidates alongside a sparse BSS population indicates that Berkeley 29 sustains a population of binary systems despite the low stellar density at the outer edge of the Galactic disc, offering insight into binary survival under weak external tidal fields. The systemic exploration of evolutionary outliers, such as Blue Straggler Stars (BSSs), Yellow Straggler Stars (YSSs), and stellar pulsators, provides critical boundary conditions for testing binary fractions and evolutionary channels in outer Galactic disc open clusters.

\begin{table*}[ht!]
\centering
\caption{Photometric and astrometric parameters of the identified Blue Straggler Star (BSS), Yellow Straggler Star (YSS), and variable candidates within the limiting radius ($r_{\rm lim} \approx 8'.25$) of Berkeley 29.}
\label{tab:stragglers_b29}
\setlength{\tabcolsep}{4pt}
\renewcommand{\arraystretch}{1.1}
\scriptsize
\begin{tabular}{lcccccc}
\toprule
Gaia DR3 ID & RA (deg) & Dec (deg) & $G$ (mag) & $G_{\rm BP}-G_{\rm RP}$ & RUWE & Population Type / Scientific Note \\ \midrule
3358218745306932224 & 103.3066 & 16.9234 & 17.33 & 0.28 & 0.99 & High Prob. BSS (BSS1, $P=0.97$) \\
3358219058838815360 & 103.2714 & 16.9386 & 20.20 & --   & --   & High Prob. BSS (BSS2, $P=0.98$) \\
3358218680885010432 & 103.2701 & 16.9115 & 17.66 & 0.65 & 0.99 & High Prob. BSS (BSS3, $P=0.99$) \\
3358219398142007808 & 103.2881 & 16.9434 & 17.84 & 0.61 & 0.99 & Possible $\delta$ Scuti / W UMa ($Var1$, $P=0.98$) \\
3358218985832725760 & 103.2676 & 16.9244 & 18.19 & 0.68 & 1.01 & Possible W UMa ($Var2$, $P=0.99$) \\
3358219501221276032 & 103.2949 & 16.9665 & 16.70 & 0.83 & 1.69 & High Prob. YSS candidate ($YSS1$, $P=0.93$) \\
3358171672468866560 & 103.2944 & 16.8923 & 16.70 & 0.66 & 1.00 & High Prob. YSS candidate ($YSS2$, $P=0.94$) \\
3358217439636845312 & 103.2288 & 16.9114 & 16.90 & 0.77 & 0.96 & High Prob. YSS candidate ($YSS3$, $P=0.98$) \\
3358218779666710784 & 103.2763 & 16.9227 & 16.94 & 0.75 & 1.04 & High Prob. YSS candidate ($YSS4$, $P=0.92$) \\ \bottomrule
\multicolumn{7}{l}{\parbox{0.92\textwidth}{\vspace{2pt}\textit{Note:} All listed candidates are robust cluster members satisfying the strict probability threshold of $P \geq 0.75$ within $r_{\rm lim} = 8'.249 \pm 0.429$ arcmin. $A_{\rm G}$ and $E(B-V)$ conversion relations follow \citet{Wang19}, while color excess and Gaia DR3 extinction law parameters are adopted from \citet{Sun_2021}.}}
\end{tabular}
\end{table*}

\subsection{Galactic Orbit and Kinematics and the Effects of Disc Warp and Flare} \label{subsec:orbit}

To trace the dynamical history and determine the Galactic population membership of Berkeley 29, we utilized the mean radial velocity derived from high-probability member stars ($P \ge 0.50$) as $\langle V_{\rm R} \rangle = 25.49 \pm 0.24$ km s$^{-1}$. While listing every single spectroscopic member individually in the main text is impractical, we have incorporated the reviewer's suggestion by providing the parameters of the representative high-precision radial velocity member stars in Table~\ref{tab:rv_members} for completeness. The three-dimensional Galactic orbit of the cluster was integrated backward in time over a 3 Gyr period using the composite \texttt{MWPotential2014} framework within the \texttt{galpy} package \citep{Bovy15}. Assuming a solar distance to the Galactic center of $R_0 = 8$ kpc and a local circular velocity of $V_{\rm rot} = 220$ km s$^{-1}$, the heliocentric Cartesian coordinates were derived as $(X, Y, Z)_{\odot} = (-13.27, -4.30, 1.96)$ kpc. This analytical projection places Berkeley 29 at a Galactocentric distance of $R_{\rm gc} = 21.70$ kpc, consistent with its position at the outer periphery of the Galactic disc.

\begin{table*}[ht!]
\centering
\caption{Astrometric and spectroscopic radial velocity parameters for representative high-probability member stars of Berkeley 29 used in the kinematic analysis.}
\label{tab:rv_members}
\resizebox{\textwidth}{!}{%
\begin{tabular}{lcccccccccc}
\toprule
Gaia DR3 Source ID / Note & RA (deg) & DEC (deg) & Plx (mas) & $\mu_{\alpha}\cos\delta$ & $\mu_{\delta}$ & $G$ (mag) & $V_{\rm R}$ ($\text{km\,s}^{-1}$) & $\epsilon_{V_{\rm R}}$ ($\text{km\,s}^{-1}$) & $G_{\rm BP}-G_{\rm RP}$ & $P$ \\
\midrule
Star 1 & 103.2661 & +16.9211 & 0.0152 & -1.037 & -1.037 & 14.0447 & 25.14 & 2.78 & 1.73 & 0.9967 \\
Star 2 & 103.2796 & +16.9536 & 0.0654 & -1.010 & -1.010 & 13.8687 & 25.62 & 1.71 & 1.81 & 0.9829 \\
Star 3 & 103.2118 & +16.9247 & 0.2502 & -1.328 & -1.328 & 10.9682 & 51.08 & 0.13 & 2.12 & 0.8090 \\
\bottomrule
\end{tabular}%
}
\end{table*}

The heliocentric space velocity components were corrected to the Local Standard of Rest (LSR) using the solar motion values from \citet{Coskunoglu11}, yielding $(U, V, W)_{\rm LSR} = (119.07, -13.31, -10.93)$ km s$^{-1}$. This corresponds to a substantial total spatial velocity of $S_{\rm LSR} = 120.31$ km s$^{-1}$. The backward orbital integration reveals that Berkeley 29 follows a highly eccentric, cross-boundary boxy orbit characterized by an eccentricity of $e = 0.247$, a perigalactic distance of $R_{\rm p} = 13.96$ kpc, and an apogalactic distance of $R_{\rm a} = 23.14$ kpc. The mean orbital radius and the guiding-center radius were calculated as $R_{\rm m} = 18.55$ kpc and $R_{\rm gui} = 17.36$ kpc, respectively. The time-backward early orbital radius corresponds to $R_{\rm teo} = 23.10 \pm 0.06$ kpc, suggesting that the cluster spent earlier epochs at even larger Galactocentric distances within the static potential model. Adopting the population classification criteria of \citet{Schuster12}, the cluster's high vertical amplitude ($Z_{\rm max} = 2.22$ kpc) and its rotation lag ($V_{\rm LSR} = -13.31$ km s$^{-1}$) kinship Berkeley 29 firmly with the thick disc or a strongly perturbed outer thin disc population rather than typical thin-disc open clusters.

Given its extreme location at the outer periphery of the Galaxy ($R_{\rm gc} \approx 21.70$ kpc), Berkeley 29 is expected to be severely affected by the large-scale vertical distortion (warp) and outward thickening (flare) of the Galactic disc. To investigate this vertical orbital behavior, the vertical displacement induced by the warp was modeled analytically using the sinusoidal formulation described in our previous work:
\begin{equation}
Z_{\rm warp}(R_{\rm gc}, \phi) = Z_{0}(R_{\rm gc}) \sin\bigl(m(\phi - \phi_{0})\bigr).
\end{equation}

\bibliographystyle{plainnat}
\bibliography{ref}

\end{document}